\documentclass[
  preprint,
  titlepage,
  amsmath,amssymb,
  aps,physrev,
  floatfix
]{revtex4-2}

\usepackage[english]{babel}
\usepackage{graphicx}
\usepackage{bm}
\begin{document}
\title{\textbf{Reentrant Superconductivity and Supercurrent Rectification in a Focused-Ion-Beam-Fabricated Tungsten Island–Platinum Hybrid Structure} 
}%

\author{Dong-Xia Qu}
\email{qu2@llnl.gov}
\author{Jenny Zhou}
\author{Nick E. Teslich}
\author{George F. Chapline}

\affiliation{
Lawrence Livermore National Laboratory, 
Livermore, California 94550, USA
}

\date{\today}
\begin{abstract}
Nonreciprocal superconducting transport offers opportunities for developing superconducting rectifiers and low-dissipation superconducting electronics. However, the relationship between the supercurrent rectification effect (SRE) and local superconducting instabilities, such as weak links and phase-slip lines, remains poorly understood, particularly in systems combining spin--orbit coupling with an engineered superconducting weak-link geometry. Here, we report a magnetic-field-dependent SRE in W--Pt--SiO$_2$/Bi$_{0.91}$Sb$_{0.09}$ heterostructures fabricated by focused-ion-beam techniques. Superconducting tungsten islands on a platinum layer atop a Bi$_{0.91}$Sb$_{0.09}$ substrate exhibit a superconducting transition with an onset temperature of approximately $5.9\,\mathrm{K}$ and reentrant superconductivity under in-plane magnetic fields. No SRE is detected at the lowest measurement temperature, whereas at elevated temperatures, a reproducible critical-current asymmetry emerges and reverses sign upon magnetic-field reversal. The voltage--current characteristics exhibit multiple voltage steps and two distinct critical currents, with rectification associated exclusively with the lower critical current. We propose a temperature-driven crossover from effectively continuous superconductivity to weak-link-dominated transport involving phase-slip-line formation and proximity-induced Josephson coupling through the platinum layer, where spin--orbit coupling may facilitate nonreciprocal supercurrent transport. These findings provide a basis for engineering W--Pt--W Josephson weak-link networks for tunable superconducting rectification.
\end{abstract}
\maketitle

\section{Introduction}
The supercurrent rectification effect, also called the superconducting diode effect, is characterized by unequal critical currents for opposite current directions, so that a superconductor is dissipationless for one direction and resistive for the other within a
range of bias current~\cite{Ando2020, Jiang2022}. It is of interest for ultralow-power rectifiers, mixers, and alternating-to-direct-current
converters~\cite{Nagaosa2024,Nadeem2023}, and has been demonstrated in superconducting superlattices and superconductor/ferromagnet multilayers~\cite{Ando2020,Narita2022}. An intrinsic SRE requires the breaking of both spatial inversion and time-reversal symmetry. Two-dimensional superconductors with strong spin--orbit coupling (SOC) are natural platforms: in a magnetic field, the interplay of SOC and Zeeman splitting can make the condensate momentum-dependent and produce asymmetric critical currents~\cite{Edelstein1995,Gorkov2001,Ilic2024}. Similar effects arise in Josephson junctions (JJs) coupled through a normal region with strong SOC~\cite{Reynoso2008,Reynoso2012,
Konschelle2015,Bergeret2015}, where SOC and Zeeman splitting can induce an anomalous phase shift and, together with multiple transmission channels or higher harmonics of the current--phase relation, unequal critical currents. Platinum has strong SOC~\cite{Guo2008}, and SOC-mediated junctions, including those with Pt barriers, have been explored for nonreciprocal supercurrent~\cite{Baumgartner2022,Jeon2022,Ilic2024}.

Spatially inhomogeneous superconductors offer another route to nonreciprocal transport. Their order parameter and local critical currents vary in space, giving rise to weak links and phase-slip processes; phase-slip centers and phase-slip lines (PSLs) produce characteristic voltage steps in the voltage--current ($V$--$I$)
characteristics~\cite{Skocpol1974,Sivakov2003}. FIB-deposited amorphous tungsten shows multiple resistive transitions and field-induced recovery
of zero resistance~\cite{Sun2013Voltage,Cordoba2013,Kumar2024}. How the coupling between superconducting islands and phase-slip processes affects supercurrent rectification in inhomogeneous networks remains unclear. We previously reported two-dimensional superconductivity at a Bi$_{0.91}$Sb$_{0.09}$/Pt interface fabricated by FIB deposition~\cite{Qu2013}, which combines interfacial superconductivity, strong SOC, and structural inversion asymmetry.

Here we report magnetic-field-dependent supercurrent rectification in FIB-deposited W--Pt--SiO$_2$/Bi$_{0.91}$Sb$_{0.09}$ heterostructures, in which W islands on a Pt layer bridge a narrow SiO$_2$ strip. The devices become superconducting near $5.7\,\mathrm{K}$, consistent with amorphous W, and show reentrant superconductivity in in-plane magnetic fields. At $T = 4.30\,\mathrm{K}$, the critical currents are unequal for opposite current directions, with a polarity that reverses with the field, whereas no rectification is resolved at $0.35\,\mathrm{K}$. The $V$--$I$ curves show two critical currents with different temperature dependences, and only the lower one rectifies. These results point to weak inter-island links, possibly coupled through the Pt layer, as the origin of the effect.

\section{\label{sec:level1}Results}
\subsection{Device Architecture and Fabrication}

\begin{figure}[h]
\centering
\includegraphics[width=0.95\textwidth]{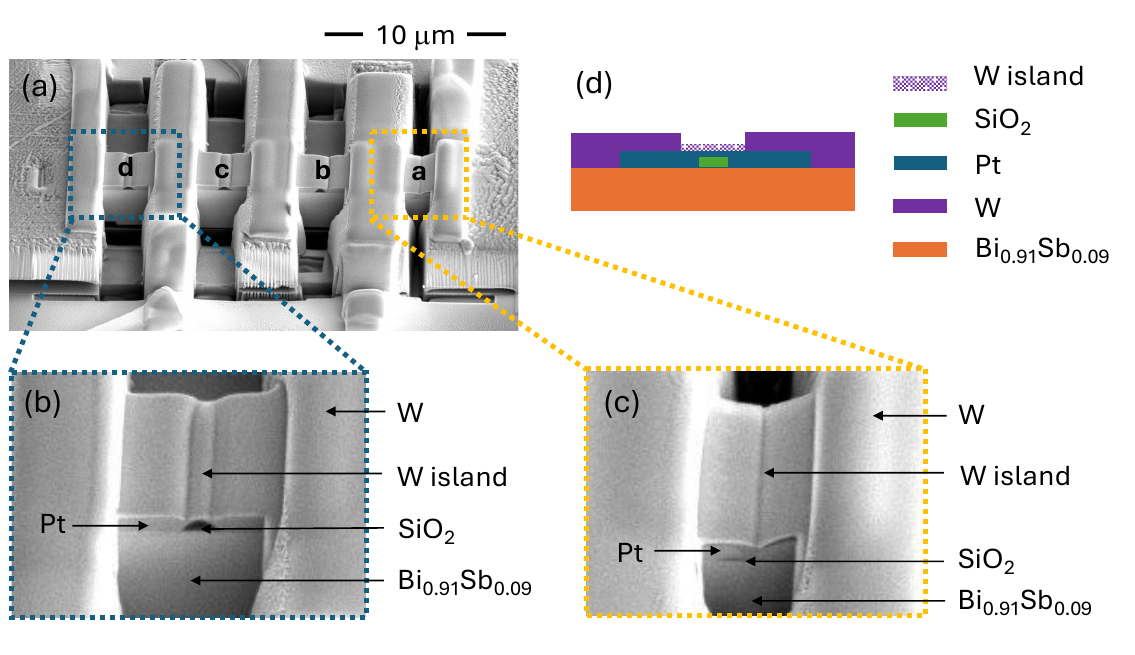}
\caption{\textbf{Superconducting device incorporating four W--Pt--SiO$_2$/Bi$_{0.91}$Sb$_{0.09}$ heterostructures.}
(a) Scanning electron microscopy (SEM) image of the device. The four heterostructures are marked \textbf{a}, \textbf{b}, \textbf{c}, and \textbf{d}, where \textbf{b} and \textbf{c} are combined into a single structure, referred to as sample \textbf{bc}.
(b) Enlarged SEM image of the leftmost heterostructure (sample \textbf{d}).
(c) Enlarged SEM image of the rightmost heterostructure (sample \textbf{a}).
(d) Schematic cross-section of a W--Pt--SiO$_2$/Bi$_{0.91}$Sb$_{0.09}$ heterostructure, showing the W electrodes, W islands on the platinum layer, SiO$_2$ insulating region, and underlying Bi$_{0.91}$Sb$_{0.09}$.}\label{Figure1}
\end{figure}

The W--Pt--SiO$_2$ heterostructures were fabricated on a Bi$_{0.91}$Sb$_{0.09}$ single-crystal flake using a focused ion beam (FIB) with a Ga$^{+}$ beam. The flake was first transferred with a micromanipulator to the
center of a pre-patterned Au electrode structure on a SiO$_2$/Si substrate and contacted to the Au pads by W strips. Silicon dioxide, tungsten, and platinum were deposited by 
focused ion beam-induced deposition using tetraethyl 
orthosilicate (TEOS), $\mathrm{Si(OC_2H_5)_4}$, tungsten 
hexacarbonyl, $\mathrm{W(CO)_6}$, and 
trimethyl\hspace{0pt}(methylcyclopentadienyl)\hspace{0pt}platinum(IV), 
$\mathrm{(CH_3)_3Pt(C_5H_4CH_3)}$, as the respective 
precursors. The Ga$^{+}$ ion beam current used for SiO$_2$, W, and Pt deposition 
was 93~pA. An approximately $200\,\mathrm{nm}$-wide SiO$_2$ strip was first deposited on the flake, followed by a Pt layer across the strip. Elongated W electrodes were then deposited on the Pt layer. W islands formed in the region between the electrodes through lateral spreading during W deposition. The microstructures and morphologies of the deposited W islands have been characterized and 
reported previously~\cite{Qu2024}. Finally, the structure was patterned into a narrow bridge by Ga$^{+}$ ion milling. As shown in Fig.~\ref{Figure1}(a), the gaps between the W electrodes are 1.8, 2.6, 3.3, and 2.6 $\mu$m for samples \textbf{a}, \textbf{b}, \textbf{c}, and \textbf{d}, respectively. The estimated bridge width is approximately 2.9 $\mu$m, defined along the elongated direction of the electrodes. The estimated SiO$_2$, Pt, and W thicknesses are 250, 300, and 550 nm, respectively.

Transport measurements were performed in a $^3$He cryostat (base temperature $0.35\,\mathrm{K}$) equipped with a superconducting magnet, with the magnetic field applied in the plane of the sample and perpendicular to the current. Four-terminal measurements were carried out using a Keithley 6221 AC/DC current source and a Keithley 2182A nanovoltmeter. The differential resistance, $\mathrm{d}V/\mathrm{d}I$, was measured using the differential conductance mode of the Keithley 6221/2182A measurement system.

Two-dimensional superconductivity was previously observed at the Pt/Bi$_{0.91}$Sb$_{0.09}$ interface prepared by FIB-assisted deposition, with $T_c \approx 1.8\,\mathrm{K}$ and without reaching zero resistance~\cite{Qu2018}. The superconducting transition, the zero-resistance state, and the
critical currents reported below (Figs.~\ref{Figure2}--\ref{Figure5}) occur
well above $1.8\,\mathrm{K}$ and are therefore attributed to the W islands. In the gap region, the SiO$_2$ strip electrically isolates 
the Pt layer from the underlying flake, confining current flow to the W/Pt structure above the strip in the superconducting state. A residual contribution from the Pt/Bi$_{0.91}$Sb$_{0.09}$ 
interface at temperatures below $1.8\,\mathrm{K}$, including the measurements at $0.35\,\mathrm{K}$, cannot be excluded. However, this contribution is unlikely to govern the observed critical currents, because the interfacial conduction channel retains a finite resistance and is shunted by the superconducting W network. Pt and W have strong spin--orbit coupling (SOC), and topological surface states in Bi-based topological insulators have been extensively investigated through quantum oscillations in electrical and thermoelectric transport measurements~\cite{Qu2012,Qu2013}. The heterostructure also has structural inversion asymmetry, which makes it a platform for studying the SRE in a magnetic field.

\subsection{Temperature-Dependent Resistance and Superconducting Transition}
\begin{figure}[h]
\centering
\includegraphics[width=0.95\textwidth]{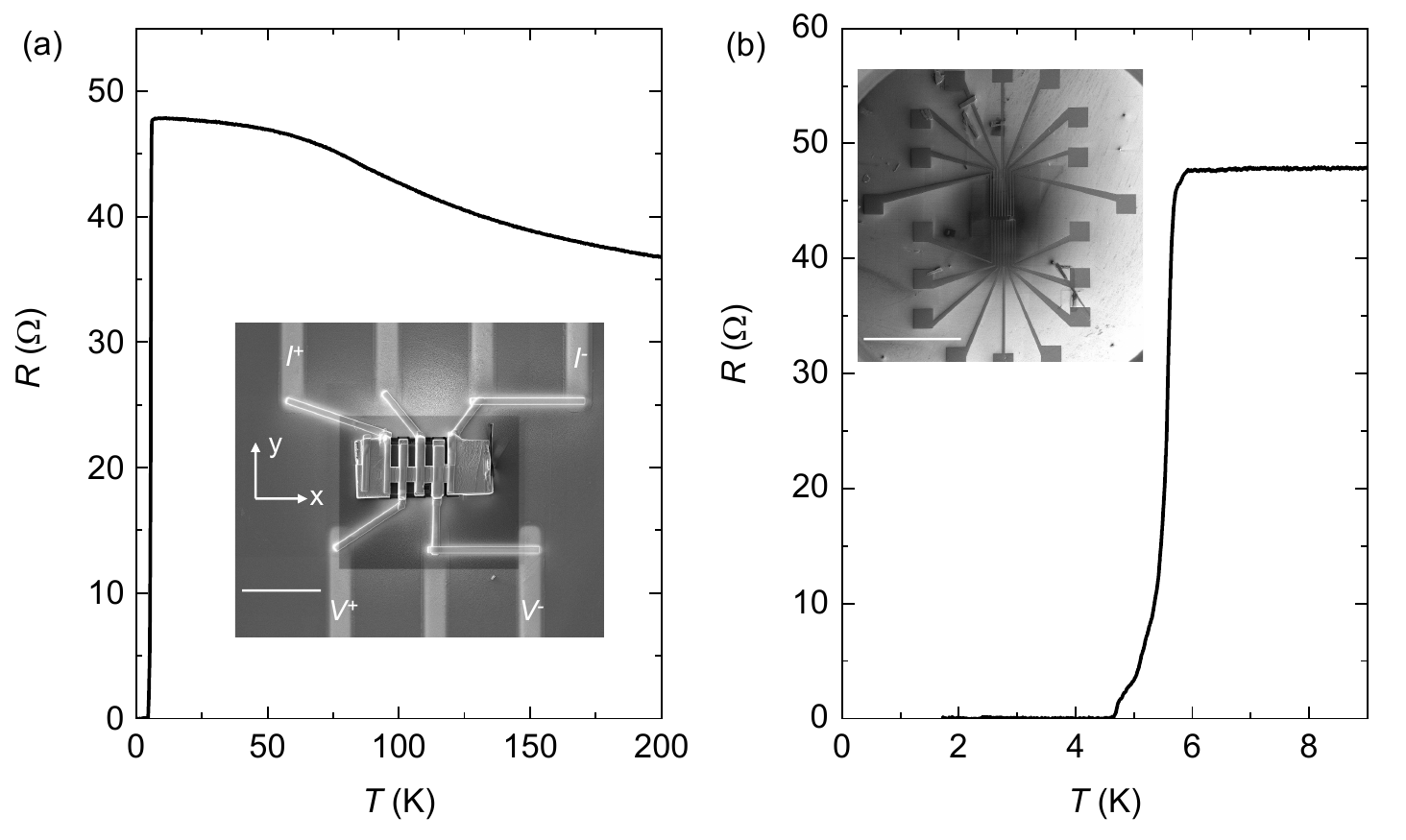}
\caption{\textbf{Temperature dependence of the resistance of sample a.}
(a) Resistance $R$ as a function of temperature $T$ from $200\,\mathrm{K}$ down to the superconducting transition. The inset shows a scanning electron microscopy (SEM) image of the device, illustrating the four-terminal measurement configuration with a current of 0.1~$\mu$A for sample \textbf{bc} (current leads $I^{+}$ 
and $I^{-}$ and voltage leads $V^{+}$ and $V^{-}$), along with the in-plane coordinate axes $x$ and $y$.
Sample \textbf{a} is measured in a quasi-four-terminal configuration using the four rightmost leads. The scale bar is $25\,\mu\mathrm{m}$. (b) Enlarged view of the low-temperature region, showing the superconducting transition. The inset is an SEM image of the device and its electrical contact pads. The scale bar is $1\,\mathrm{mm}$.}
\label{Figure2}
\end{figure}

The temperature-dependent resistance ($R$--$T$) curve of the heterostructure exhibits a clear superconducting transition with a transition width of approximately $1.3\,\mathrm{K}$. Figure~\ref{Figure2}(a) shows the $R$--$T$ curve of sample \textbf{a}, measured in the quasi four-terminal configuration. As the temperature decreases from $200\,\mathrm{K}$, the resistance increases gradually from approximately $37\,\Omega$ to $48\,\Omega$ before the onset of the superconducting transition. This relatively weak temperature dependence, with a negative temperature coefficient of resistance in the normal state, may be associated with disorder introduced during FIB-assisted deposition and the heterogeneous, island-like nature of the device.

Figure~\ref{Figure2}(b) shows an enlarged view of the $R$--$T$ curve in the low-temperature regime. The transition has an onset at approximately
$5.9\,\mathrm{K}$, and the resistance reaches zero below approximately $4.6\,\mathrm{K}$. We define $T_c$ as the temperature at which $R = 0.9R_N$, where $R_N = 48\,\Omega$ is the normal-state resistance just above the onset, giving $T_c = 5.7\,\mathrm{K}$. This $T_c$ is slightly higher than that reported for amorphous W nanostrips fabricated by focused ion beam-assisted deposition~\cite{Sun2013Voltage}. Unlike crystalline $\alpha$-W, which has a superconducting transition temperature of approximately 11 mK, amorphous tungsten ($a$-W) thin films exhibit substantially enhanced transition temperatures of several kelvin~\cite{PhysRevB.109.104519}. 

In the present heterostructure, the onset of the superconducting transition at approximately $5.9\,\mathrm{K}$ may be associated with the emergence of local superconductivity within the W islands, whereas the zero-resistance state below approximately $4.6\,\mathrm{K}$ suggests the formation of a continuous superconducting path across the heterostructure via proximity coupling through the Pt layer. The $\sim$1.3\,K difference between these temperatures may therefore reflect the progressive establishment of phase coherence between neighboring
W islands.

\subsection{Magnetic Field Dependence and Reentrant Superconductivity}
\begin{figure}[h]
\centering
\includegraphics[width=0.95\textwidth]{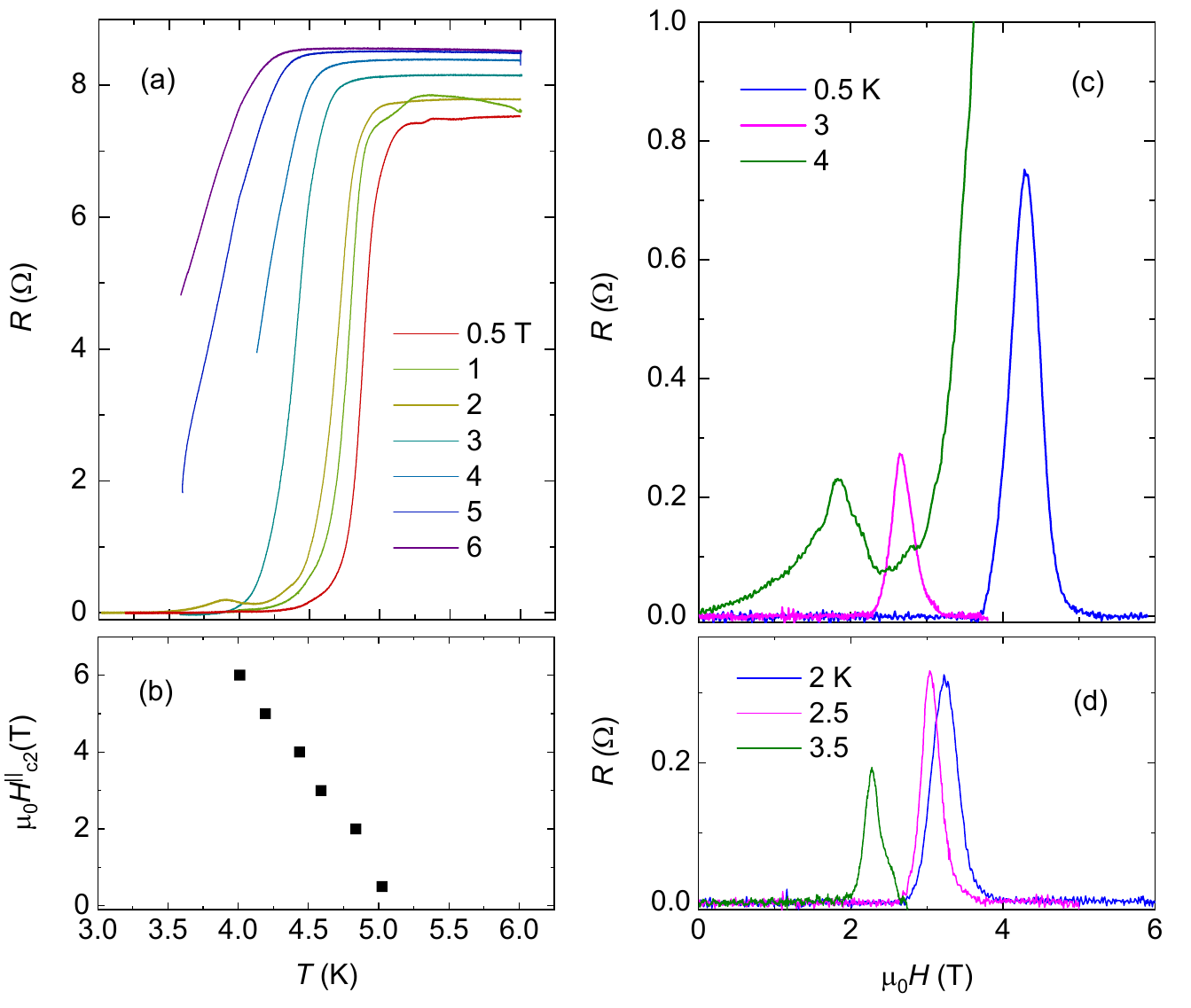}
\caption{
\textbf{Magnetic-field dependence of the superconducting transition and reentrant superconductivity.}
The magnetic field is applied parallel to the sample surface, along the $y$ direction defined in the inset of Fig.~\ref{Figure2}(a).
(a) Temperature dependence of the resistance 
of sample \textbf{bc} under various in-plane magnetic fields ranging from $0.5$ to $6\,\mathrm{T}$. The current is injected through leads $I^+$ and $I^-$, and the voltage is measured across leads $V^+$ and $V^-$, as illustrated in the inset of Fig.~\ref{Figure2}(a).
(b) Temperature dependence of the in-plane upper critical field, $\mu_0H_{c2}^{\parallel}$, extracted from the superconducting transitions of sample \textbf{bc} shown in (a).
(c, d) Magnetoresistance traces of samples 
\textbf{bc} and \textbf{a}, respectively, 
measured at various temperatures, showing reentrant 
superconducting behavior upon increasing the applied 
magnetic field.
}
\label{Figure3}
\end{figure}

The superconducting properties of the heterostructures are further investigated under external magnetic fields applied parallel to the sample surface. In addition to the conventional field-induced suppression of superconductivity, we observe an intriguing reentrant superconducting behavior, in which the dissipationless superconducting state is recovered upon increasing the applied magnetic field.

Figure~\ref{Figure3}(a) shows the temperature dependence of the resistance of sample \textbf{bc} under in-plane magnetic fields ranging from $0.5$ to $6\,\mathrm{T}$, measured at temperatures above
$3.5\,\mathrm{K}$. As expected, the superconducting transition shifts toward lower temperatures with increasing magnetic field. The in-plane
upper critical field, $\mu_0H_{c2}^{\parallel}$, is extracted from these $R$--$T$ curves using the criterion $R = 0.9R_N$, and its temperature
dependence is presented in Fig.~\ref{Figure3}(b). Below $3.5\,\mathrm{K}$, the reentrant behavior described below complicates the interpretation of the magnetoresistance.

The magnetoresistance traces measured at fixed temperatures, including temperatures below $3.5\,\mathrm{K}$, show a nonmonotonic field
dependence, as shown in Figs.~\ref{Figure3}(c) and (d) for samples \textbf{bc} and \textbf{a}, respectively. With increasing field, a
finite resistance first develops from the zero-resistance state, and zero resistance is recovered at higher fields. For sample \textbf{bc}, the resistance peak moves to lower fields with increasing temperature, from approximately $4.3\,\mathrm{T}$ at $0.5\,\mathrm{K}$ to $2.7\,\mathrm{T}$ at $3\,\mathrm{K}$ and $1.8\,\mathrm{T}$ at $4\,\mathrm{K}$. At $4\,\mathrm{K}$, the resistance is only partially
suppressed after the peak before rising rapidly at higher fields. Sample \textbf{a} shows qualitatively similar behavior, indicating that the
reentrant response is reproducible.

The observed reentrant superconductivity may be associated with field-dependent vortex and phase-slip dissipation in the spatially inhomogeneous superconducting structure. A phase slip involves a
transient local suppression of the superconducting order parameter, accompanied by a $2\pi$ change in the superconducting phase difference,
giving rise to a finite voltage. In superconducting thin films, such processes can develop into extended phase-slip lines (PSLs), particularly in regions where superconductivity is locally weakened by
structural imperfections or geometrical
constrictions~\cite{Skocpol1974,Sivakov2003,Paradiso2019, Kumar2024}. In our heterostructure, the boundaries and narrow connecting regions between neighboring W islands may provide favorable nucleation sites for
these dissipative processes.

Although a magnetic field generally suppresses the superconducting order parameter, it can also reduce phase-slip dissipation in confined superconductors. For quasi-one-dimensional wires, theory predicts that a weak field can shorten the charge-imbalance relaxation length and enhance the critical currents of the phase-slip process, thereby
reducing the phase-slip resistance~\cite{Vodolazov2007}, and
field-induced recovery of zero resistance has been reported in current-driven Zn nanowires~\cite{Chen2009}. In FIB-deposited W-based
nanowires, the recovery of zero resistance at high fields has been attributed to the self-induced trapping of vortices by surface
superconductivity~\cite{Cordoba2013}. In that picture, densely packed vortices confined in narrow regions suppress the local order parameter and create potential wells that arrest vortex motion, so that the
phase-slip activation energy increases with field until the suppression of surface superconductivity prevails. The resistance therefore rises as
vortices enter, passes through a maximum, and then decreases. In perforated TiN films, superconducting regions around the holes induce superconductivity in the narrow connecting regions via the proximity
effect~\cite{Cordoba2013}, which is analogous to what we propose for the coupling between neighboring W islands through the Pt layer.

The magnetic field in Ref.~\cite{Cordoba2013} was applied perpendicular to the substrate, whereas ours is applied in the plane of the sample, so we invoke their picture as a qualitative analogy only; its in-plane counterpart has not been established. Within this picture, the resistance peaks in our heterostructures may correspond to magnetic fields at which vortex motion or phase-slip processes become most pronounced, whereas the subsequent recovery of zero resistance may result from a field-induced suppression of these dissipative processes. This interpretation is consistent with the multiple voltage steps observed in the $V$--$I$ characteristics (Sec.~\ref{sectionE}).

\subsection{Magnetic Field Dependence of Supercurrent Rectification}\label{sectionD}

\begin{figure}[t]
\centering
\includegraphics[width=6in]{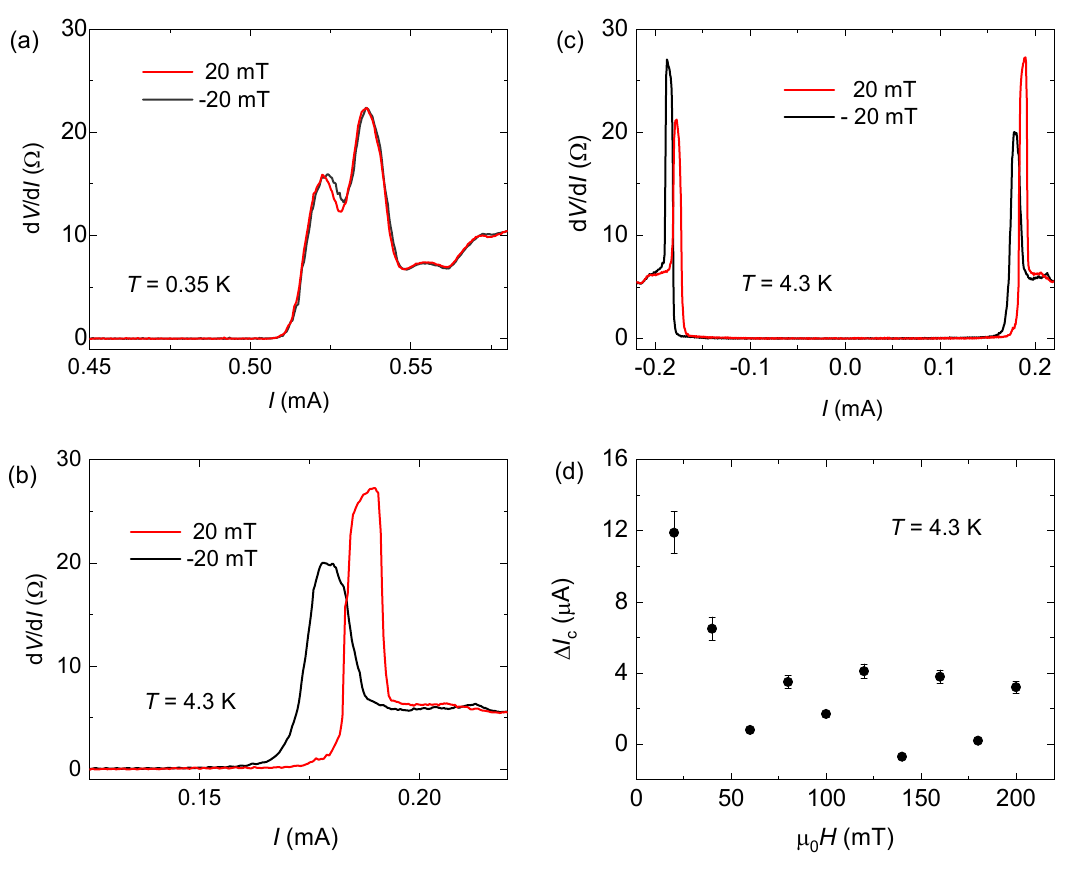}
\caption{\textbf{Differential resistance and supercurrent rectification
of sample a.}
(a) Differential resistance, $\mathrm{d}V/\mathrm{d}I$, as a function of
the bias current $I$ applied along the $x$ direction, measured at
$T = 0.35\,\mathrm{K}$ in in-plane magnetic fields of
$\mu_0H = \pm 20\,\mathrm{mT}$ applied along the $y$ direction (see the
inset of Fig.~\ref{Figure2}(a)). No supercurrent rectification is
resolved at this temperature. (b, c) $\mathrm{d}V/\mathrm{d}I$ as a function of $I$ at $T = 4.30\,\mathrm{K}$ for $\mu_0H = \pm20\,\mathrm{mT}$. Panel (b) shows an enlarged view of the positive-current region of panel (c). The critical-current asymmetry reverses upon reversal of the magnetic field. (d) Critical-current asymmetry
$\Delta I_c = I_c^{+}-|I_c^{-}|$ as a function of the in-plane magnetic field $\mu_0H$ at $T = 4.30\,\mathrm{K}$. Here $I_c^{+}>0$ and $I_c^{-}<0$ are the critical currents for positive and negative current directions at a given field, taken from the positions of the sharp peaks
in $\mathrm{d}V/\mathrm{d}I$.}
\label{Figure4}
\end{figure}

We further examine nonreciprocal superconducting transport, i.e., the supercurrent rectification effect, in which the critical currents differ for the two current directions. Figures~\ref{Figure4}(a) and (c) show the differential 
resistance, $\mathrm{d}V/\mathrm{d}I$, of sample \textbf{a} as a function of the bias current $I$ applied along the $x$ direction, measured under in-plane magnetic fields of $\mu_0H = \pm 20\,\mathrm{mT}$ applied along the $y$ direction at $T = 0.35$ and $4.30\,\mathrm{K}$, respectively. The sharp peaks in $\mathrm{d}V/\mathrm{d}I$ mark the transition from the dissipationless to the resistive state, and the critical currents $I_c^{+}$ and $I_c^{-}$ for positive and negative current directions are extracted from the positions of these peaks.

At $T = 4.30\,\mathrm{K}$, the critical currents shift distinctly upon reversal of the magnetic field, revealing a field-dependent SRE, i.e., $I_c^{+}(H) \neq |I_c^{-}(H)|$. The differential resistance is approximately invariant under simultaneous reversal of current and field,
\begin{equation}
\frac{\mathrm{d}V}{\mathrm{d}I}(I,H) \simeq
\frac{\mathrm{d}V}{\mathrm{d}I}(-I,-H),
\label{eq:symmetry}
\end{equation}
\noindent equivalently $I_c^{+}(H)\simeq|I_c^{-}(-H)|$, so the polarity of the SRE reverses with the field. This shows that the stability of the dissipationless state depends on the relative orientation of the field
and the supercurrent. Similar behavior was observed in four samples fabricated and measured under similar conditions.

To quantify the SRE, we define the critical-current asymmetry $\Delta I_c(H) = I_c^{+}(H)-|I_c^{-}(H)|$. Figure~\ref{Figure4}(d) shows $\Delta I_c$ at $T = 4.30\,\mathrm{K}$ for fields up to 200\,mT. The magnitude of $\Delta I_c$ is largest, approximately $12\,\mu\mathrm{A}$, at $\mu_0H = 20\,\mathrm{mT}$ and decreases at higher fields, with fluctuations. 

No SRE is discernible at $T = 0.35\,\mathrm{K}$. One possible explanation is that at low temperatures the islands are strongly coupled, so that the weak-link contribution to the critical current is too small to give a resolvable asymmetry. At $T = 4.30\,\mathrm{K}$, just below the zero-resistance temperature in Fig.~\ref{Figure2}(b), the weakened order parameter may leave the regions connecting neighboring islands as weak links, whose coupling relies on proximity-induced superconductivity in the Pt layer. Such weak links may facilitate nonreciprocal transport in an in-plane field. One possible microscopic origin is Rashba-type SOC from the inversion asymmetry at the W-island/Pt interface~\cite{Guo2008}, which, together with time-reversal symmetry breaking by the field, allows nonreciprocal transport for a field perpendicular to the current, as in our geometry.

These observations suggest that localized weak-link regions and phase-slip processes may play a role in enabling supercurrent rectification. Supercurrent rectification has been experimentally demonstrated in Nb-based Josephson junctions incorporating a Pt weak-link~\cite{Jeon2022}. These results provide an experimental precedent for Pt-mediated nonreciprocal Josephson transport. Together with our observations, these findings motivate studies of deliberately engineered W--Pt--W Josephson junctions and weak-link networks, in which Pt serves as the normal-metal barrier with strong SOC. Interfacial inversion symmetry breaking, SOC, and Zeeman splitting can produce an asymmetric current--phase relation and hence unequal critical currents for opposite current directions, as reported in other spin--orbit-coupled superconducting systems~\cite{Baumgartner2022,Jeon2022,Ilic2024}. Such structures would offer a controlled platform for identifying the microscopic origin of the SRE and its dependence on weak-link geometry, interface properties, and spin--orbit interactions.

\subsection{Temperature Evolution of Two Distinct Superconducting Critical Currents}\label{sectionE}

\begin{figure}[ht] \vspace{0pt}
\includegraphics[width=1\textwidth]{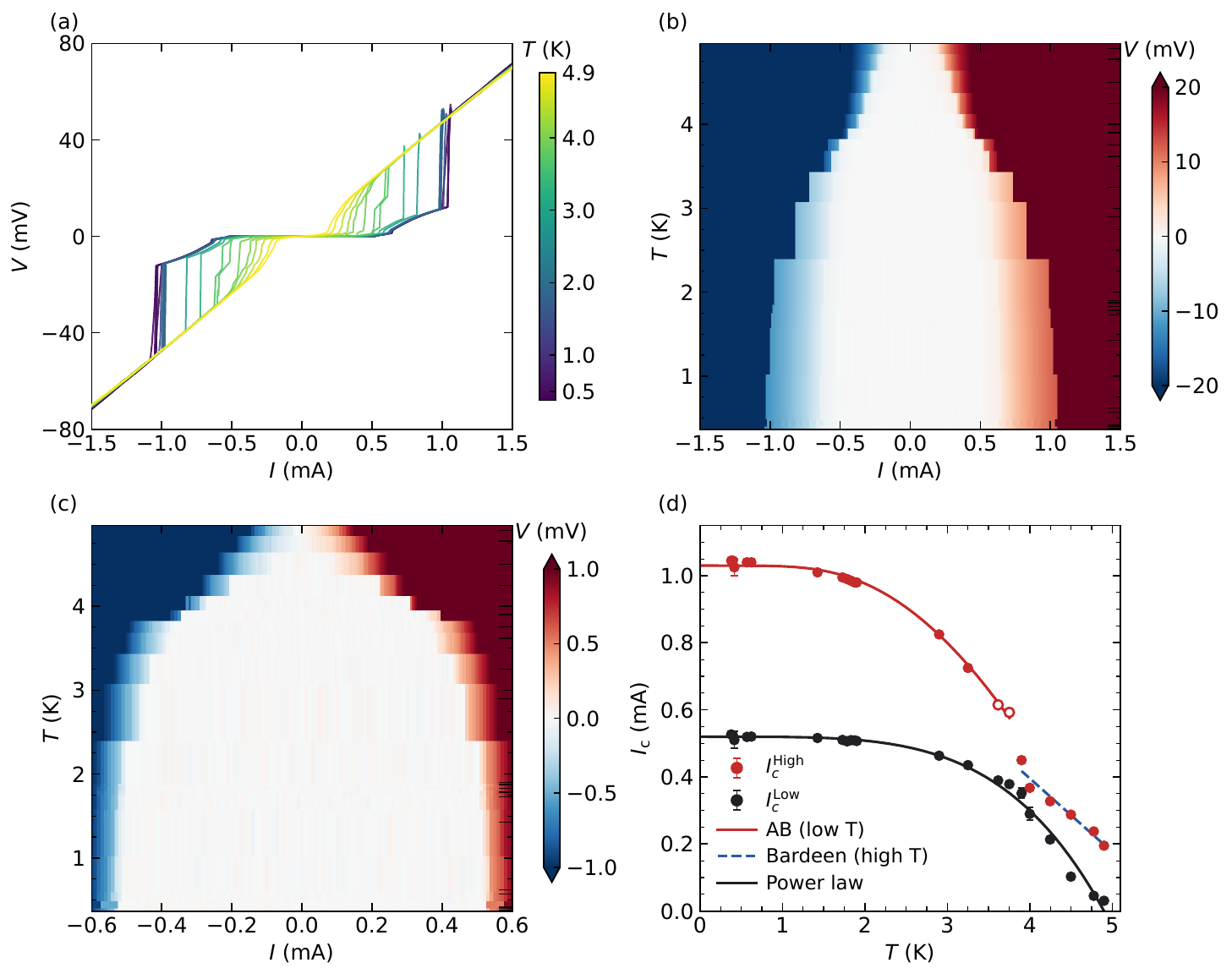} 
\caption{
\textbf{Temperature-dependent voltage--current characteristics 
and two distinct critical currents.}
(a) $V$--$I$ characteristics of sample \textbf{a} at temperatures 
ranging from 0.38 to 4.90 K in zero magnetic field.
(b) Two-dimensional color map of the voltage as a function 
of bias current and temperature, revealing the evolution 
of the high-current transition.
(c) Enlarged view of the low-current regime ($|I|\leq 0.6$ mA), highlighting the onset of dissipation at the lower critical current. (d) Temperature dependences of $I_c^{\mathrm{Low}}$ (black circles) 
and $I_c^{\mathrm{High}}$ (red circles). The open red circles denote measurements exhibiting multiple voltage steps in the high-current regime. The red solid, blue dashed, and black solid curves represent fits to the Ambegaokar--Baratoff relation with a BCS gap given by Eq.~\eqref{eq:AB}, the Bardeen expression given by 
Eq.~\eqref{eq:Bardeen}, and the empirical power law given by 
Eq.~\eqref{eq:Ic_low}, respectively.
}
\label{Figure5}
\end{figure}

Figure~\ref{Figure5}(a) shows the voltage--current ($V$--$I$) characteristics of sample \textbf{a} in zero magnetic field at temperatures ranging from 0.38 to 4.90 K. At low temperatures, as the magnitude of the bias current increases, a finite voltage develops above a low critical current, $I_c^{\mathrm{Low}}$, followed by intermediate voltage jumps at certain temperatures and a large, abrupt voltage jump in the vicinity of a high critical current, $I_c^{\mathrm{High}}$, indicating a multistage transition from the dissipationless state to the normal resistive state. Such voltage steps have been attributed to spatially localized weak spots and the formation of resistive PSLs, which can nucleate in regions where structural imperfections locally suppress superconductivity~\cite{Skocpol1974,Sivakov2003}. No discernible hysteresis was observed in the $V$--$I$ curves upon reversing the current sweep direction, suggesting that thermal bistability is unlikely to be the dominant mechanism responsible for the 
voltage steps.

Figures~\ref{Figure5}(b) and \ref{Figure5}(c) show two-dimensional color maps of the voltage as a function of bias current and temperature over the current ranges of $\pm 1.5$ mA and $\pm 0.6$ mA, respectively. The former reveals the temperature evolution of the high-current transition, whereas the latter resolves the onset of dissipation associated with $I_c^{\mathrm{Low}}$. The temperature dependences of the two critical currents extracted from the $V$--$I$ characteristics are summarized in Fig.~\ref{Figure5}(d). The low critical current is defined as the current at which the voltage magnitude first reaches $0.1\,\mathrm{mV}$, whereas the high critical current is identified from the pronounced peak in the differential resistance, $dV/dI$, associated with the higher-current transition. The open red circles denote measurements exhibiting multiple pronounced voltage steps, for which the last pronounced transition with increasing $|I|$ is selected.

The $I_c^{\mathrm{High}}$ (red circles)  and $I_c^{\mathrm{Low}}$ (black circles) exhibit distinct functional forms. To examine 
the temperature dependence of $I_c^{\mathrm{High}}$, we compare the experimental data with the Ambegaokar--Baratoff (AB) relation and the Bardeen expression for the depairing critical current. The AB relation is given 
by~\cite{Ambegaokar1963}
\begin{equation}
I_c^{\mathrm{High}}(T) = I_c^{\mathrm{High}}(0)\,
\frac{\Delta(T)}{\Delta(0)}
\tanh\!\left(\frac{\Delta(T)}{2k_{\mathrm{B}}T}\right),
\label{eq:AB}
\end{equation}
\noindent where $\Delta(T)$ is the temperature-dependent superconducting energy gap, described by an interpolation formula in the weak-coupling isotropic BCS limit~\cite{Bardeen1957,Gross1986},
\begin{equation}
\Delta(T) = \Delta(0)
\tanh\left[
1.74\sqrt{\frac{T_c^{\mathrm{fit}}}{T}-1}
\right],
\label{eq:BCS_gap}
\end{equation}
\noindent with $\Delta(0)=1.764k_{\mathrm{B}}T_c^{\mathrm{fit}}$. Fitting the experimental data below approximately 3.8 K yields $I_c^{\mathrm{High}}(0)=1.03\,\mathrm{mA}$ and $T_c^{\mathrm{fit}}=5.05\,\mathrm{K}$.

For comparison, the Bardeen expression for the depairing 
critical current~\cite{Bardeen1962} is given by
\begin{equation}
I_c^{\mathrm{High}}(T) = I_c^{\mathrm{High}}(0)
\left[
1-\left(\frac{T}{T_c^{\mathrm{fit}}}\right)^2
\right]^{3/2}.
\label{eq:Bardeen}
\end{equation}
\noindent Fitting the experimental data above approximately 3.8 K yields an extrapolated zero-temperature critical current of $I_c^{\mathrm{High}}(0)=0.91\,\mathrm{mA}$ and $T_c^{\mathrm{fit}}=6.14\,\mathrm{K}$, with the latter being comparable to the onset temperature of the superconducting transition ($\sim 5.9\,\mathrm{K}$).

As shown in Fig.~\ref{Figure5}(d), the AB relation provides better agreement with the experimental data at low temperatures, whereas the Bardeen expression provides slightly better agreement at elevated temperatures. A similar crossover from AB to Ginzburg--Landau behavior has been discussed in the context of granular superconductors consisting of Josephson-coupled superconducting grains~\cite{Clem1987}. The observed temperature dependence of $I_c^{\mathrm{High}}$ may therefore reflect a crossover from Josephson-coupling-limited transport to a regime in which suppression of the superconducting order parameter within the W islands becomes increasingly important. 

In contrast, $I_c^{\mathrm{Low}}$ remains nearly temperature 
independent at low temperatures and exhibits a more rapid 
suppression at elevated temperatures. Phenomenological 
power-law expressions have previously been employed to describe the temperature dependence of critical currents in spatially inhomogeneous superconductors exhibiting phase-slip processes~\cite{Bawa2015}. To capture the temperature dependence observed in our heterostructure, we employ an empirical fitting function of the form
\begin{equation}
I_c^{\mathrm{Low}}(T) =
I_c^{\mathrm{Low}}(0)
\left[
1-\left(\frac{T}{T_c^{*}}\right)^n
\right],
\label{eq:Ic_low}
\end{equation}
\noindent where $T_c^{*}$ is the effective transition temperature and $n$ is a phenomenological parameter characterizing the temperature dependence of the critical current. The fit yields $I_c^{\mathrm{Low}}(0)=0.52\,\mathrm{mA}$, 
$T_c^{*}\approx4.90\,\mathrm{K}$, and $n=4.23$. Notably, the extracted $T_c^{*}$ is close to the 
zero-resistance transition temperature of approximately $4.6\,\mathrm{K}$, determined from the $R$--$T$ characteristics in Fig.~\ref{Figure2}(b), consistent with the interpretation that $I_c^{\mathrm{Low}}$ corresponds 
to the onset of dissipation associated with the formation of phase-slip lines in the superconducting W--Pt network.

The distinct temperature dependences of the two critical currents may reflect a temperature-dependent evolution of the superconducting connectivity of the W-island/Pt 
network. At low temperatures, the W islands are expected to be strongly coupled. As the temperature increases, the superconducting order parameter and superfluid density decrease, and superconductivity may be preferentially suppressed in the weaker regions connecting neighboring islands. Consequently, inter-island coupling may increasingly 
rely on the proximity effect in the underlying Pt 
layer~\cite{Eley2012}. In this picture, $I_c^{\mathrm{Low}}$ marks the onset of dissipation 
associated with the formation of phase-slip lines in the weaker regions of the superconducting network, whereas $I_c^{\mathrm{High}}$ reflects the breakdown of the more robust superconducting pathways.

\section{Conclusion}
In summary, we have observed magnetic-field-dependent supercurrent rectification in W/Pt heterostructures fabricated by focused-ion-beam
deposition. The resistance shows a superconducting transition with an onset at approximately $5.9\,\mathrm{K}$ and zero resistance below approximately $4.6\,\mathrm{K}$. Under in-plane magnetic fields, the heterostructures show reentrant superconductivity, which we discuss in terms of field-dependent vortex and phase-slip dissipation. The $V$--$I$ characteristics show two critical currents, $I_c^{\mathrm{Low}}$ and $I_c^{\mathrm{High}}$, with different temperature dependences. At $T = 4.30\,\mathrm{K}$, only
$I_c^{\mathrm{Low}}$ shows rectification, with an asymmetry of approximately $12\,\mu\mathrm{A}$ at $\mu_0H = 20\,\mathrm{mT}$ whose sign reverses with the field, while no rectification is resolved at
$T = 0.35\,\mathrm{K}$. These observations suggest that supercurrent rectification is associated with the onset of phase-slip-induced dissipation in the weaker regions of the superconducting W-island network, where inter-island coupling may be mediated by the proximity effect in the Pt layer. Deliberately engineered W–Pt–W Josephson junctions would provide a platform for testing this interpretation and elucidating the microscopic origin of the observed nonreciprocity.

\begin{acknowledgments}
We would like to thank Nick Du and Jianyang Qi for helpful discussions. This work was performed under the auspices of the US Department of Energy by Lawrence Livermore National Laboratory under Contract No. DE-AC52-07NA27344. This work was supported by the Laboratory Directed Research and Development (LDRD) Program at Lawrence Livermore National Laboratory (LLNL) under the projects 24-LW-020 and 26-ERD-010.
\end{acknowledgments}


\bibliography{Reference}

\end{document}